\documentclass[%
 reprint,
 superscriptaddress,
 amsmath,amssymb,
 pre,
]{revtex4-2}

\usepackage{graphicx}
\usepackage{subfig}
\usepackage{dcolumn}
\usepackage{bm}

\begin{document}


\title{Light polarization randomization in disordered systems}

\author{Roman S. Puzko}
	\email{roman998@mail.ru}
	\affiliation{%
		Institute for Theoretical and Applied Electromagnetics, Russian Academy of Sciences, Moscow, Russia
	}
\author{Anton I. Ignatov}
	\affiliation{%
		Institute for Theoretical and Applied Electromagnetics, Russian Academy of Sciences, Moscow, Russia
	}
	\affiliation{%
		Dukhov Research Institute of Automatics, ul. Sushchevskaya 22, 127030 Moscow, Russian Federation
	}
\author{Alexander M. Merzlikin}%
	\affiliation{%
		Institute for Theoretical and Applied Electromagnetics, Russian Academy of Sciences, Moscow, Russia
	}

\date{\today}

\begin{abstract}
Propagation of polarized light through a disordered system of identical uniaxial layers with randomly oriented in-plane optical axes is studied numerically. Through propagation light loses memory of the incident linear polarization, with approximately exponential relaxation. Polarization randomization is defined by a set of principally new scales - characteristic randomization lengths for the polarization -- ellipse orientation and ellipticity. The qualitatively different frequency dependences of the polarization randomization lengths and the Anderson localization length establish distinct scales for polarization-memory loss and localization. By contrast, the phase and polarization randomization lengths follow similar frequency dependences over broad spectral intervals, with deviations near frequencies satisfying specific phase conditions within individual layers. These results demonstrate the multiscale character of polarized-wave transport in disordered anisotropic layered systems.
\end{abstract}

\maketitle

\section{Introduction}
\label{sec:intro}

The rapid development of electrodynamics in recent decades has been stimulated by the transfer of concepts from the quantum theory of solids. The interdisciplinary exchange has led to such fields as photonic crystals~\cite{ref1}, topological insulators~\cite{ref2,ref3}, light diffusion~\cite{ref4,ref5}, weak localization~\cite{ref6,ref7}, and Anderson localization of light~\cite{ref8,ref9}.

The similarity of wave equations in quantum mechanics and electrodynamics is distinct in the case of one-dimensional systems. The problem of an electromagnetic wave traveling through a one-dimensional system of isotropic layers can be reduced to that for a scalar wave which is identical to the quantum mechanical problem with the proper changes of notations~\cite{ref5}. For this reason, many studies on light propagation in inhomogeneous media, including the classical monograph~\cite{ref5}, have largely relied on the scalar approximation (e.g.,~\cite{ref10,ref11}).

However, the vector nature of electromagnetic waves must be taken into account in the case of two- or three-dimensional scatterers or layers made of anisotropic materials. The polarization of light significantly influences the scattering properties of random systems and can substantially affect wave transport and localization. In three dimensions, accounting for the vector character of light was found to prevent Anderson localization in the random point-scatterer model studied in~\cite{ref12}, whereas full-wave simulations have demonstrated localization in random aggregates of overlapping metallic spheres~\cite{ref13}, emphasizing the importance of the scattering model. In one-dimensional anisotropic photonic crystals, hybridization of Bloch waves with different polarizations gives rise to additional band gaps~\cite{ref14,ref15,ref16,ref17,ref18,ref19,ref20}.

\begin{figure*}[t]
	\subfloat[\label{fig:system-a}]{\includegraphics[width=0.48\textwidth]{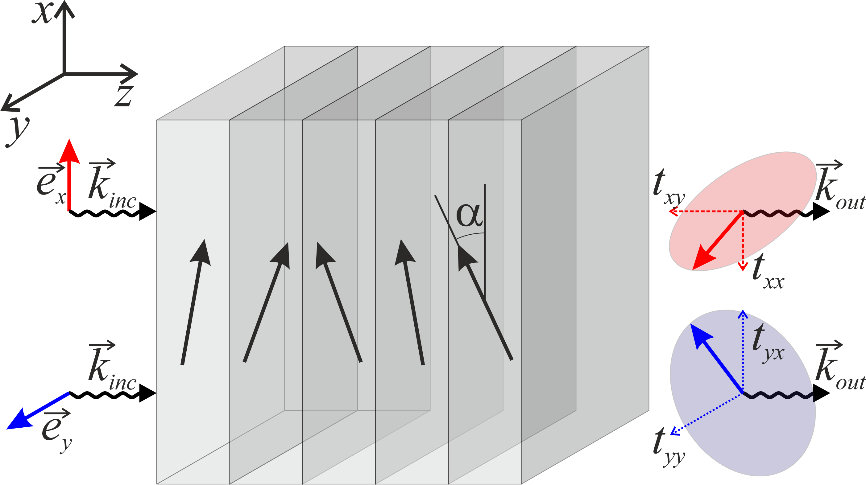}}
	\hfill
	\subfloat[\label{fig:system-b}]{\includegraphics[width=0.48\textwidth]{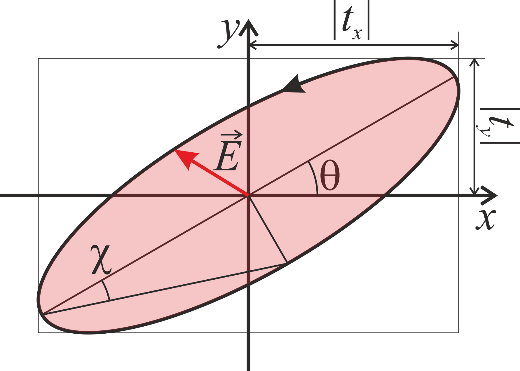}}
	\caption{\label{fig:system}%
		(a) Fragment of the random layered system composed of uniaxial optical material. Arrows within each layer indicate the in-plane \((xy)\) orientation of the optical axes. The rotation angle \(\alpha\) of each axis is measured from the \(x\)-axis. \(\vec{k}_{inc}\) denotes the wavevector of the incident wave. (b) Polarization ellipse characterizing the state of the transmitted wave.}
\end{figure*}

Disordered stacks of layers exhibit remarkable polarization properties. In particular, disordered stacks of anisotropic layers have been studied as a means to produce polarization-insensitive broadband reflectors, an alternative to omnidirectional mirrors~\cite{ref21}. The magneto-optic layers lead to the splitting of Anderson localization length for different polarizations~\cite{ref22}.

The connection between localization in disordered layered systems and the formation of random Bragg reflectors~\cite{ref23} further motivates examining the interplay between polarization evolution and localization in disordered anisotropic layered systems. The scattering of polarized light in random media is commonly associated with light depolarization in the three-dimensional case. The characteristic scales of this process are governed by the depolarization coefficients, which can be expressed through the scattering-matrix elements of the medium~\cite{ref24}. T-matrix approaches provide a complementary statistical description of polarization-dependent scattering in such three-dimensional multiple-scattering media~\cite{ref27,ref28}. Notably, depolarization can be strongly suppressed: experiments on birefringent liquid-crystal elastomer films have shown that orientational order of anisotropic elements can preserve the polarization state—or, equivalently, polarization memory—even in a strongly scattering environment~\cite{ref29}. The degree of orientational order therefore determines whether a correlation between the incident and outgoing polarization states is maintained or destroyed. This becomes particularly transparent in one dimension. In a lossless layered system with randomly oriented in-plane optical axes, every individual realization remains fully polarized, so no true depolarization occurs; nevertheless, orientational disorder of the layers randomizes the polarization ellipse and erases the memory of the incident polarization state. This loss of polarization memory can be described stochastically in terms of the Stokes parameters~\cite{ref25,ref26}. Thus, the same factor—the degree of orientational order—controls whether the polarization state is preserved or forgotten, both in scattering media and in one-dimensional anisotropic layered systems.

The existence of such polarization randomization as an additional spatial scale naturally raises the question of its relation to Anderson localization. The conventional theory of Anderson localization is based on one-parameter scaling~\cite{ref30,ref31}. Nevertheless, a number of studies~\cite{ref32,ref33,ref34,ref35,ref36} discuss the violation of this one-parameter scaling due to additional spatial scales in wave propagation. In disordered layered systems, studies of Faraday-active stacks have revealed polarization self-organization accompanied by changes in localization and transmission statistics~\cite{ref37}. This raises the question of how polarization randomization---or, equivalently, loss of polarization memory---correlates with Anderson localization of light.

Here, we study polarization evolution in a reciprocal system of identical uniaxial layers with randomly oriented in-plane optical axes. We introduce characteristic randomization lengths based on the polarization and phase statistics of the complex transmission coefficients and compare them with the Anderson localization length. The polarization randomization lengths exhibit frequency dependences qualitatively different from that of the localization length, while the orientation and ellipticity randomization lengths show similar spectral trends to each other, with pronounced differences near specific phase conditions within individual layers. These findings establish the multiscale character of polarized-wave transport in disordered anisotropic layered media.

\section{The system under study}
\label{sec:system}

As the simplest model we consider a one-dimensional random system of anisotropic layers made of a uniaxial nonabsorbing material. All layers are identical and differ only in the orientation of their optical axes (see Fig.~\ref{fig:system}), which are randomly distributed in the plane of layers. It is assumed that the angles \(\alpha\) of the optical axes' orientations are uniformly distributed within a small interval for all layers. In other words, in the absence of disorder, this system represents a uniform uniaxial anisotropic material.

Consider a linearly polarized wave incident normally on the layers. We study the change of wave polarization as it propagates through the described system. To exclude surface effects, such as Fabry--Perot resonances of the system, it is immersed in a uniform anisotropic medium corresponding to the system without disorder.

\section{Randomization of light polarization}
\label{sec:polarization}

In general, the polarization of a linearly polarized wave switches to elliptical after propagation through two layers with noncollinear optical axes due to the difference in optical paths for the ordinary and extraordinary components.

To describe the polarization state of an electromagnetic wave, the Stokes vector formalism is commonly used. This approach allows any polarization state to be represented as a four-dimensional column vector
\begin{equation}
	\vec{S}
	=
	\begin{pmatrix}
		I\\
		Q\\
		U\\
		V
	\end{pmatrix}
	=
	\begin{pmatrix}
		|E_x|^2+|E_y|^2\\
		|E_x|^2-|E_y|^2\\
		2|E_x||E_y|\cos\Delta\\
		-2|E_x||E_y|\sin\Delta
	\end{pmatrix},
	\label{eq:stokes}
\end{equation}
where \(E_x,E_y\) are the complex amplitudes of the electric field components along the \(x\) and \(y\) axes, and \(\Delta\) is the phase difference between them. An alternative and geometrically intuitive way to describe the polarization state is to switch to a parametrization of the Stokes vector using angular variables on the Poincar\'e sphere. In this representation, fully polarized radiation is described by only three independent parameters: the intensity \(I\), and the angles \(\theta\) and \(\chi\), where \(\theta\) (\(-\pi/2<\theta\le\pi/2\)) is the angle that determines the orientation of the major axis of the polarization ellipse in the \(xy\) plane, and \(\chi\) (\(-\pi/4\le\chi\le\pi/4\)) is the ellipticity angle, the tangent of which equals the ratio of the minor to the major semiaxes of the ellipse (see the coordinate system in Fig.~\ref{fig:system}). Such a parametrization establishes a direct correspondence between the geometric characteristics of the polarization ellipse and points on the Poincar\'e sphere.

\begin{figure}[t]
	\includegraphics[width=\columnwidth]{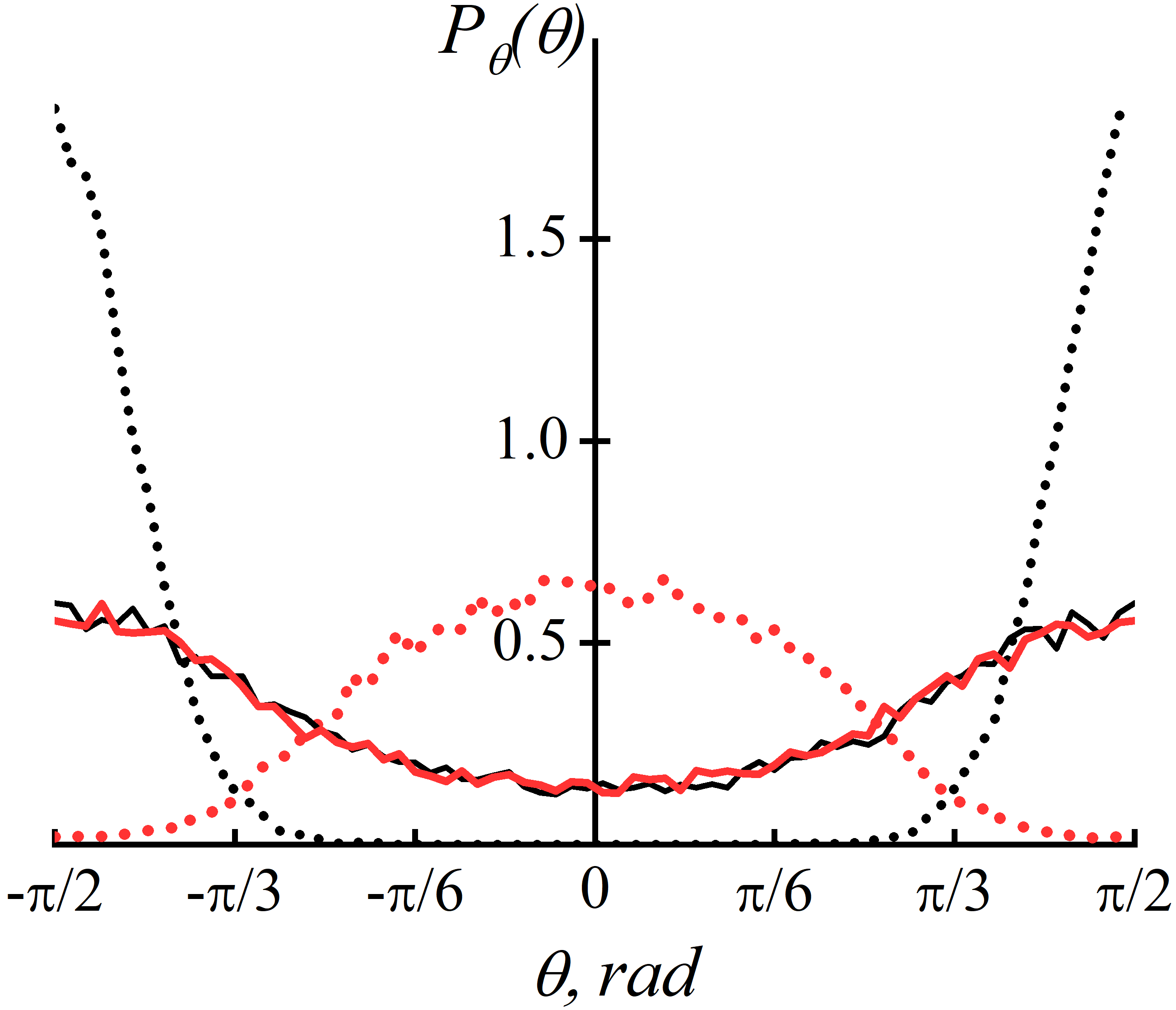}
	\caption{\label{fig:pdf-theta}%
		The probability density functions \(P_{\theta}(\theta)\) for the rotation angle of the polarization ellipse of the transmitted wave. The angle \(\theta=0\) corresponds to the orientation of the ellipse's major axis along the \(x\)-axis. Dotted and solid curves correspond to systems with 10 and 160 layers, respectively. Black and red curves indicate incident waves polarized along the \(y\)- and \(x\)-axes. Ordinary permittivity of the layers \(\varepsilon_o=\varepsilon_y=2\), extraordinary permittivity \(\varepsilon_e=\varepsilon_x=11\), normalized frequency \(k_0d=0.5\) (where \(d\) is the layer thickness), and orientation angles \(\alpha\) of the layers' optical axes (measured from the \(x\)-axis) are uniformly distributed in the interval \([-0.25,0.25]\) rad.}
\end{figure}

To build the statistics of the polarization parameters, we perform calculations over an ensemble of random system realizations. For each realization of the random system and a given linear polarization of the incident wave (oriented along the \(x\)- or \(y\)-axis), calculations yield the specific values of \(\theta\) and the ellipticity angle \(\chi\) for the polarization ellipse of the transmitted wave.

\begin{figure}[t]
	\includegraphics[width=\columnwidth]{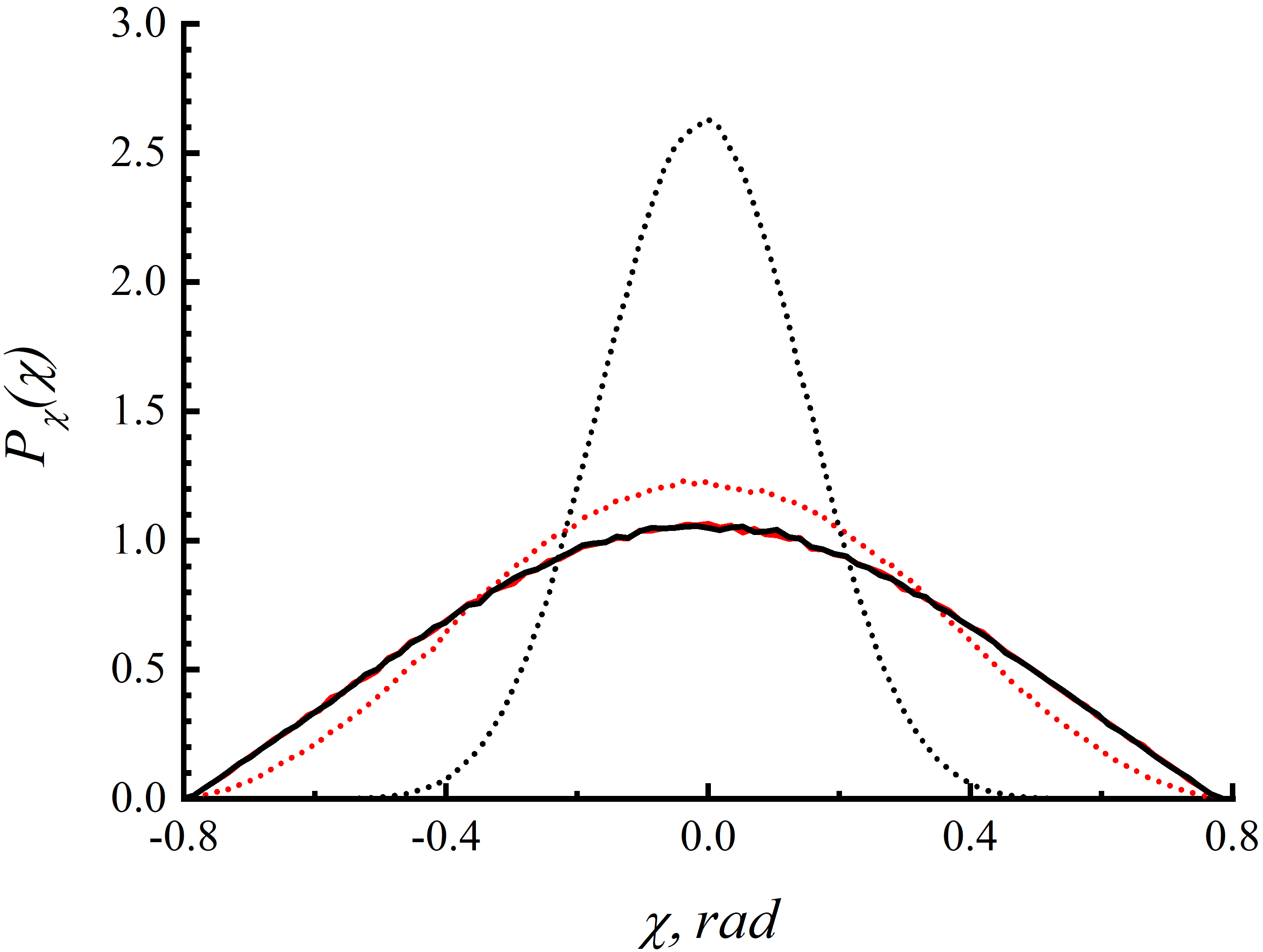}
	\caption{\label{fig:pdf-chi}%
		Probability density function of \(\chi\) for the transmitted wave polarization. Black and red curves correspond to the incident \(y\)- and \(x\)-polarized waves, respectively. Dotted and solid curves correspond to systems with 5 and 160 layers, respectively. Other parameters are the same as for Fig.~\ref{fig:pdf-theta}.}
\end{figure}

The rotation angle \(\theta\) of the polarization ellipse can be determined from the complex amplitude transmission coefficients \(t_x\) and \(t_y\). These correspond to the amplitudes of the \(x\)- and \(y\)-polarized components of transmitted wave, assuming unit amplitude for the incident wave, as follows~\cite{ref1} 
\begin{equation}
	\theta
	=
	\frac{1}{2}\arctan\!\left[
	\frac{2|t_x||t_y|}{|t_x|^2-|t_y|^2}
	\cos\left(\mathrm{Arg}(t_x)-\mathrm{Arg}(t_y)\right)
	\right]
	+
	\frac{\pi m}{2},
	\label{eq:theta}
\end{equation}
where \(m\) is an integer. The correct value of \(m\) must be chosen such that the corresponding principal axis is the major axis and the condition \(-\pi/2<\theta\le\pi/2\) is satisfied.

Thus, a probability density function (denoted \(P_{\theta}(\theta|x,N)\) or \(P_{\theta}(\theta|y,N)\)) of \(\theta\) for the transmitted wave can be defined for a given number of layers \(N\) and incident wave polarization (\(x\) or \(y\)). Fig.~\ref{fig:pdf-theta} presents these density functions \(P_{\theta}(\theta)\) for various \(N\) (shown as solid and dotted curves) and incident polarizations (different colors).

For a random system with a small number of layers (dotted curves in Fig.~\ref{fig:pdf-theta}), \(P_{\theta}(\theta)\) exhibits maxima: one near \(\theta=0\) for the \(x\)-polarized incident wave and another near \(\theta=\pi/2\) (equivalent to \(\theta=-\pi/2\)) for the \(y\)-polarized incident wave. Although these probability density functions \(P_{\theta}(\theta)\) are broadened, they still retain ``memory'' of the incident polarization for small \(N\); that is, the polarization of the transmitted wave remains strongly correlated with that of the incident wave.

For a sufficiently thick system (large number of layers \(N\), solid curves in Fig.~\ref{fig:pdf-theta}) the density functions nearly coincide. This indicates that the probability of observing a particular polarization of the transmitted wave is weakly correlated with the incident polarization. As the wave propagates through the system, its polarization becomes randomized.

\begin{figure*}[t]
	\subfloat[\label{fig:poincare-a}]{\includegraphics[width=0.48\textwidth]{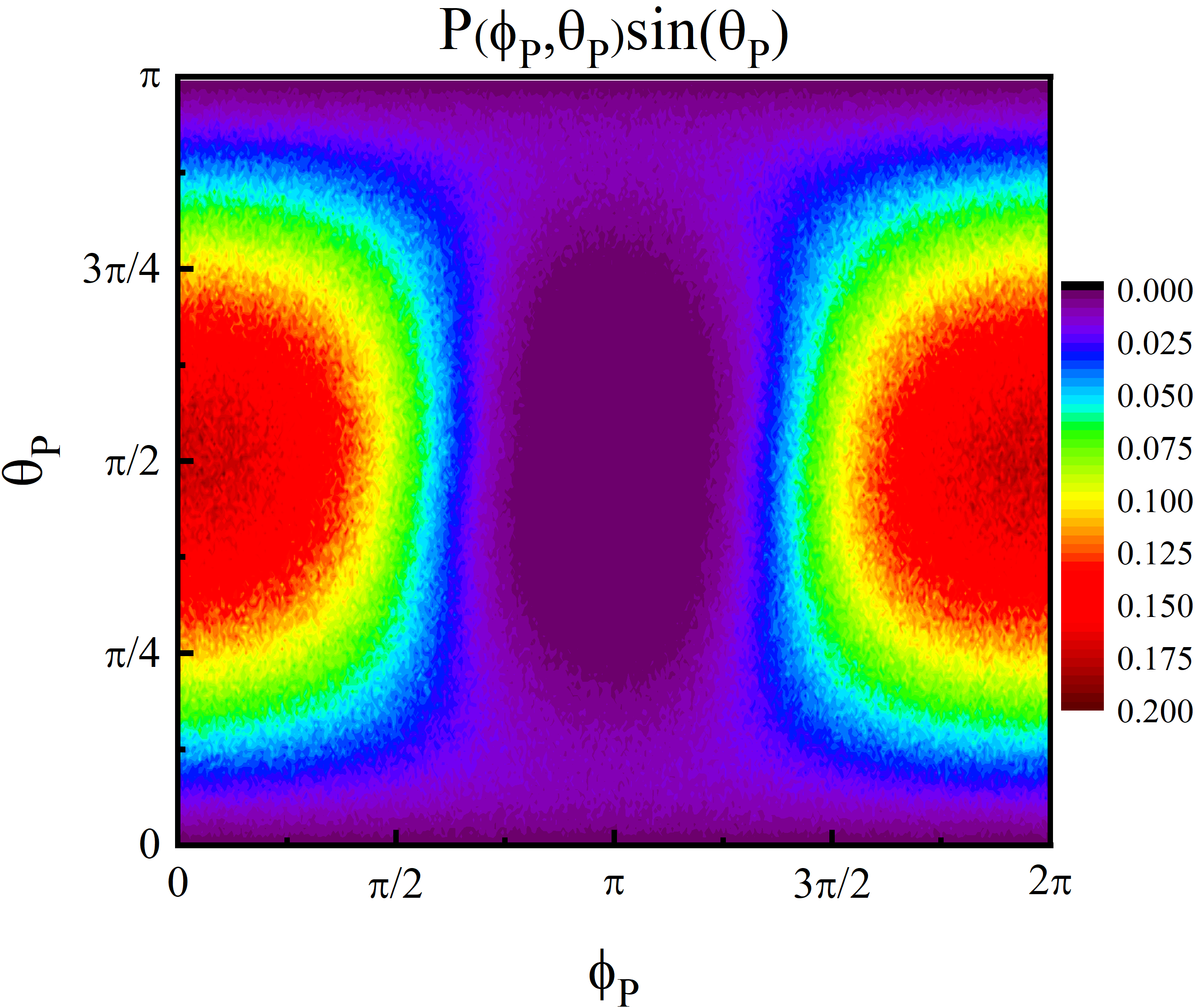}}
	\hfill
	\subfloat[\label{fig:poincare-b}]{\includegraphics[width=0.48\textwidth]{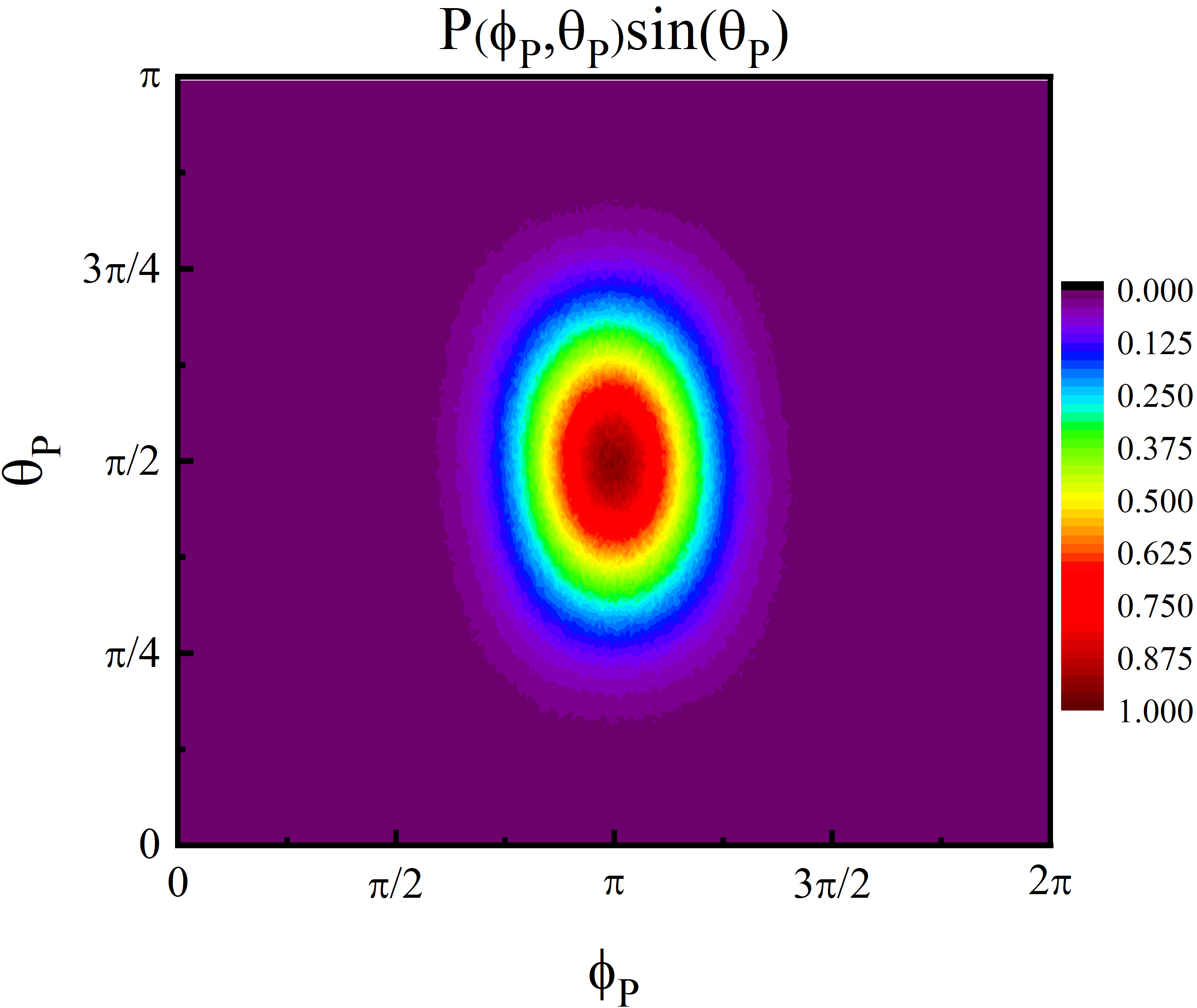}}\\
	\subfloat[\label{fig:poincare-c}]{\includegraphics[width=0.48\textwidth]{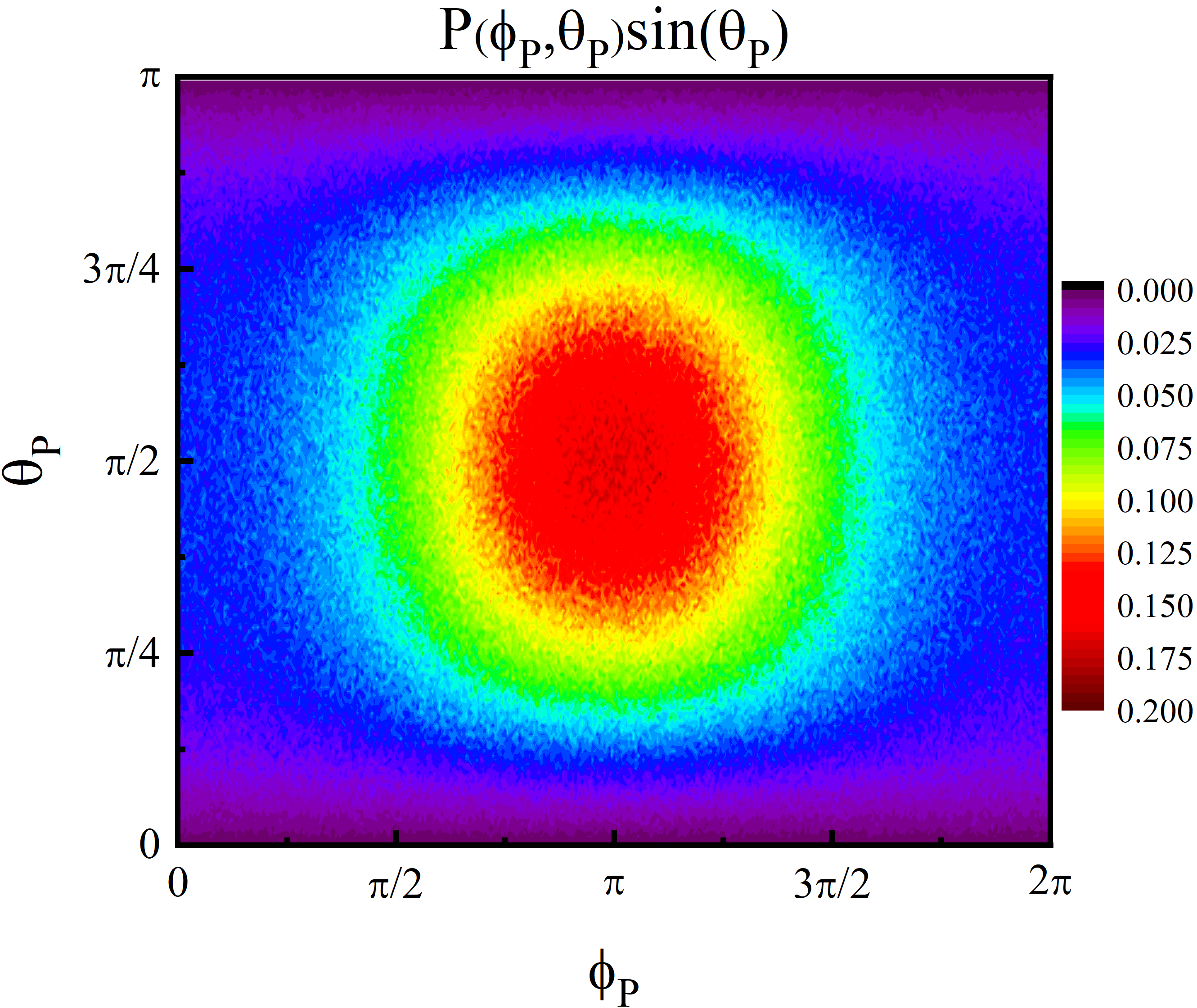}}
	\hfill
	\subfloat[\label{fig:poincare-d}]{\includegraphics[width=0.48\textwidth]{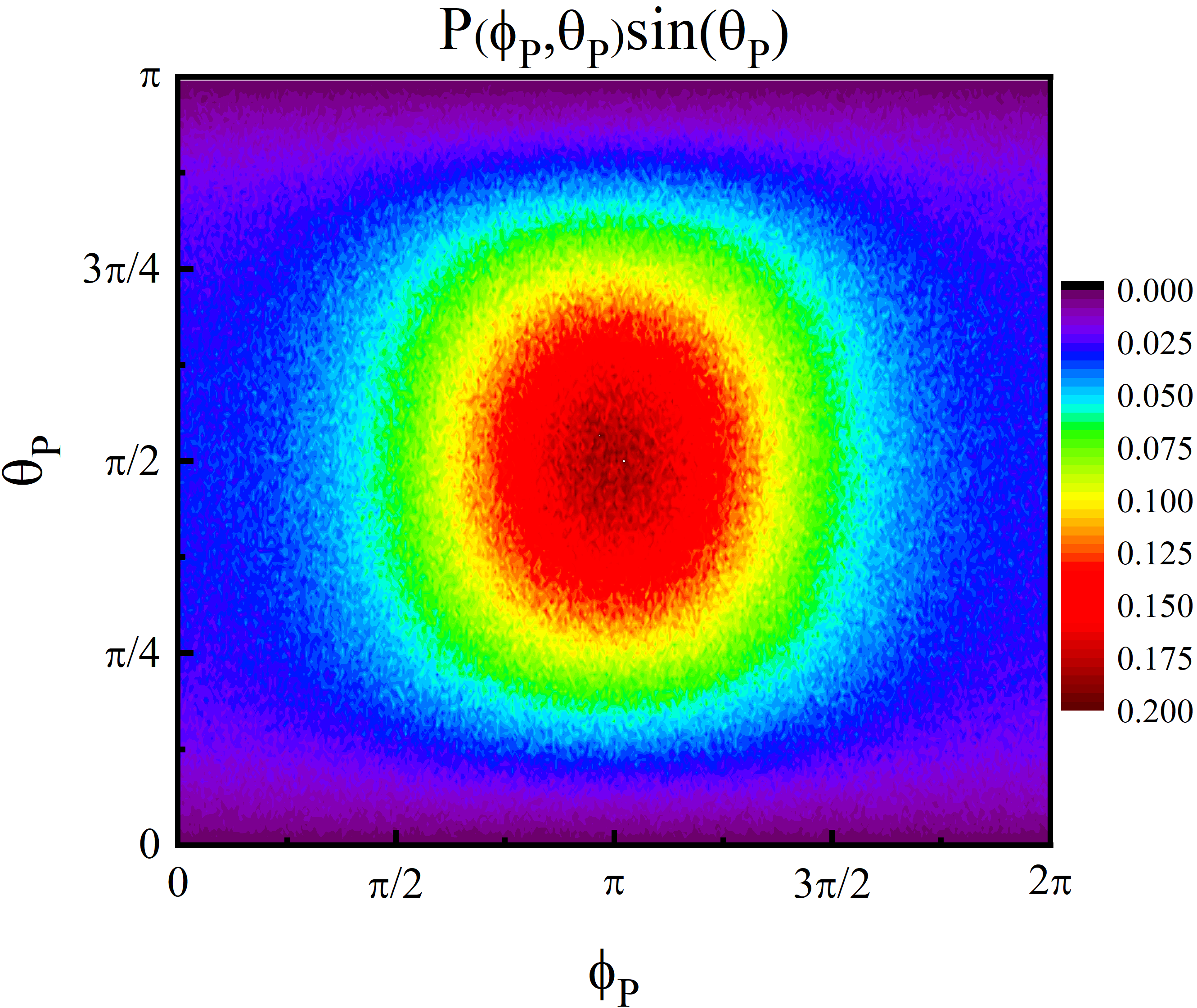}}
	\caption{\label{fig:poincare}%
		Polarization distribution of the transmitted wave on the Poincar\'e sphere for ensembles of systems composed of (a),(b) 10 layers and (c),(d) 100 layers. The ensemble size is \(10^7\). The incident radiation is linearly polarized along the \(x\)-axis (a),(c) and \(y\)-axis (b),(d). The azimuthal angle is \(\phi_P=2\theta\pmod{2\pi}\), the polar angle is \(\theta_P=\pi/2-2\chi\). The plotted quantity is \(P(\phi_P,\theta_P)\sin\theta_P\), normalized to unity over the sphere.}
\end{figure*}

The second characteristic of the polarization ellipse is the ellipticity angle \(\chi\), whose tangent is equal to the ratio of the ellipse's semiaxes, \(\tan\chi=b/a\). The ellipticity angle is related to the amplitude transmission coefficients as
\begin{equation}
	\chi
	=
	\frac{1}{2}\arcsin\!\left[
	\frac{2|t_x||t_y|}{|t_x|^2+|t_y|^2}
	\sin\left(\mathrm{Arg}(t_x)-\mathrm{Arg}(t_y)\right)
	\right].
	\label{eq:chi}
\end{equation}

As shown in Fig.~\ref{fig:pdf-chi}, which presents the probability density function of \(\chi\) for \(N=5\) and \(N=160\) layers, the condition \(a>2b\), indicating a strongly elongated polarization ellipse, holds for the majority (about \(85\%\)) of random system realizations

The correlation coefficient between the polarization-ellipse orientation \(\theta\) and the ellipticity angle \(\chi\) remains small for systems with \(N=10\), 30, 80, and 160 layers and for both polarizations considered. This indicates weak correlations between these polarization parameters under the conditions studied.

Fig.~\ref{fig:poincare} shows the distribution of the transmitted wave polarization on the Poincar\'e sphere for ensembles with different numbers of layers. In a sufficiently long system, the polarization distribution becomes independent of the incident wave polarization. After the stationary distribution is established, the polarization ellipse is an elongated one, consistent with the ellipticity distribution in Fig.~\ref{fig:pdf-chi}. Furthermore, the distribution is primarily oriented along one axis, which results from the high contrast between the ordinary and extraordinary refractive indices (see Fig.~\ref{fig:pdf-theta}).

\begin{figure}[t]
	\includegraphics[width=\columnwidth]{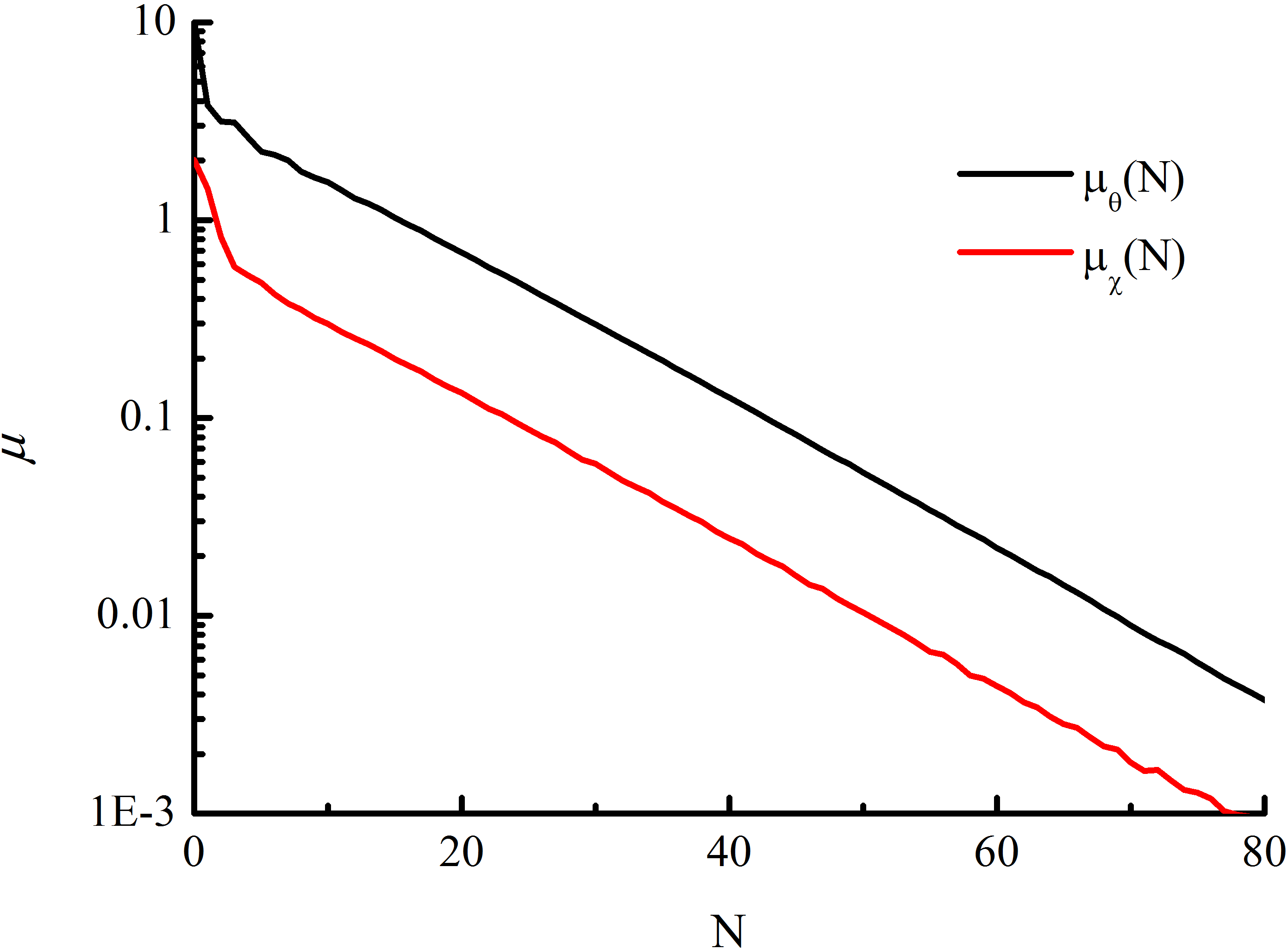}
	\caption{\label{fig:mu}%
		Dependence of \(\mu_\theta\) and \(\mu_\chi\) on the number of layers \(N\) in a random system. Parameters are identical to those in Fig.~\ref{fig:pdf-theta}.}
\end{figure}

\section{Length of polarization randomization}
\label{sec:length}

To quantify the rate of polarization randomization as the wave propagates
through the system, we introduce a measure \(\mu\) defined as
\begin{equation}
	\mu_{\theta}(N)
	=
	\int_{-\pi/2}^{\pi/2}
	\left|
	P_{\theta}(\theta|x,N)-P_{\theta}(\theta|y,N)
	\right|^{2}
	\,d\theta ,
	\label{eq:mu-theta}
\end{equation}
where \(P_{\theta}(\theta|x,N)\) and \(P_{\theta}(\theta|y,N)\) are the probability density
functions of the rotation angle \(\theta\) for the transmitted wave when the
incident wave is \(x\)- or \(y\)-polarized, respectively. The subscript \(N\)
denotes the number of layers in each random realization within the ensemble. 
The \(\mathbf{L}_2\) measure is used in our analysis; however, the qualitative results hold for other possible definitions of \(\mu\).

Numerical simulations (see Fig.~\ref{fig:mu}) reveal that the measure
\(\mu_{\theta}\) decays exponentially with the system thickness \(L=Nd\):
\begin{equation}
	\mu_{\theta}(L)
	\sim
	\exp\!\left(-L/L_{\theta}\right).
	\label{eq:mu-theta-decay}
\end{equation}
This scaling allows us to define a polarization randomization length
\(L_{\theta}\), which characterizes the system size over which the incident
polarization information is lost. By analogy with the Lyapunov exponent in
the localization theory, we also define the corresponding inverse
randomization length \(\gamma_{\theta}=L_{\theta}^{-1}\).

Similarly to Eqs.~\eqref{eq:mu-theta} and~\eqref{eq:mu-theta-decay}, we
introduce a measure \(\mu_{\chi}(N)\) between the density functions
\(P_{\chi}(\chi|x,N)\) and \(P_{\chi}(\chi|y,N)\) for the quantity \(\chi\):
\begin{equation}
	\mu_{\chi}(N)
	=
	\int_{-\pi/4}^{\pi/4}
	\left|
	P_{\chi}(\chi|x,N)-P_{\chi}(\chi|y,N)
	\right|^{2}
	\,d\chi .
	\label{eq:mu-chi}
\end{equation}
Numerical calculations show that in this case the measure
\(\mu_{\chi}(N)\) also exhibits exponential decay (see
Fig.~\ref{fig:mu}), allowing us to define the polarization randomization
length \(L_{\chi}\):
\begin{equation}
	\mu_{\chi}(L)
	\sim
	\exp\!\left(-L/L_{\chi}\right).
	\label{eq:mu-chi-decay}
\end{equation}

\section{Diffusion of polarization}
\label{sec:diffusion}

Let us examine the origin of the characteristic length scale \(L_{pol}\). To this end, we analyze the probability density functions of the rotation angle \(\theta\) of the polarization ellipse's major axis, without restricting \(\theta\) to the interval \(-\pi/2<\theta\le\pi/2\). Let us denote this unwrapped angle as \(\Theta\).

To track the transition of \(\Theta\) from one interval, \((\pi/2+\pi n,\,3\pi/2+\pi n)\), into a neighboring one, we can gradually increase the total thickness of the random system. The increment step in the optical thickness of the system is chosen to be significantly smaller than \(\pi\).

\begin{figure}[t]
	\includegraphics[width=\columnwidth]{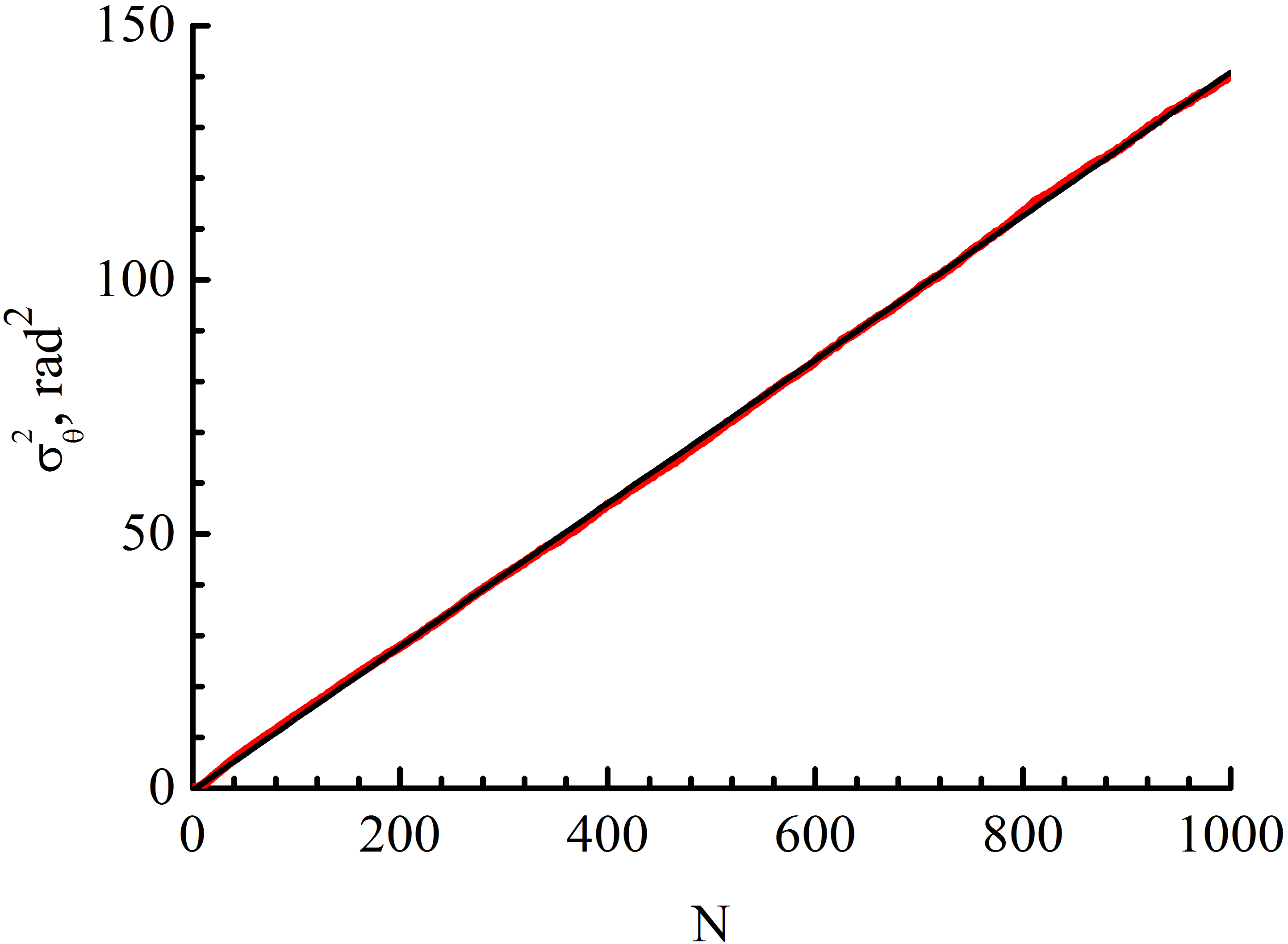}
	\caption{\label{fig:sigma}%
		Dependence of \(\sigma_\Theta^2(N)\) (red line) on the number of layers \(N\) for an incident \(x\)-polarized wave. Parameters are identical to those in Fig.~\ref{fig:pdf-theta}. Black line represents a linear fit.}
\end{figure}

Fig.~\ref{fig:sigma} shows the variance \(\sigma_\Theta^2(N)\) of the distribution for \(\Theta\) for an incident \(x\)-polarized wave as a function of the number of layers \(N\). The dependence \(\sigma_\Theta^2(N)\) is well approximated by a linear function. Thus, qualitatively, polarization randomization exhibits a diffusive character as \(N\) increases. The existence of a characteristic length scale for this process (which is absent for diffusion in an unbounded space) arises because the diffusion of the angle \(\theta\) occurs in a bounded domain \(\theta\in(-\pi/2,\pi/2]\) with periodic boundary conditions.

\begin{figure}[t]
	\includegraphics[width=\columnwidth]{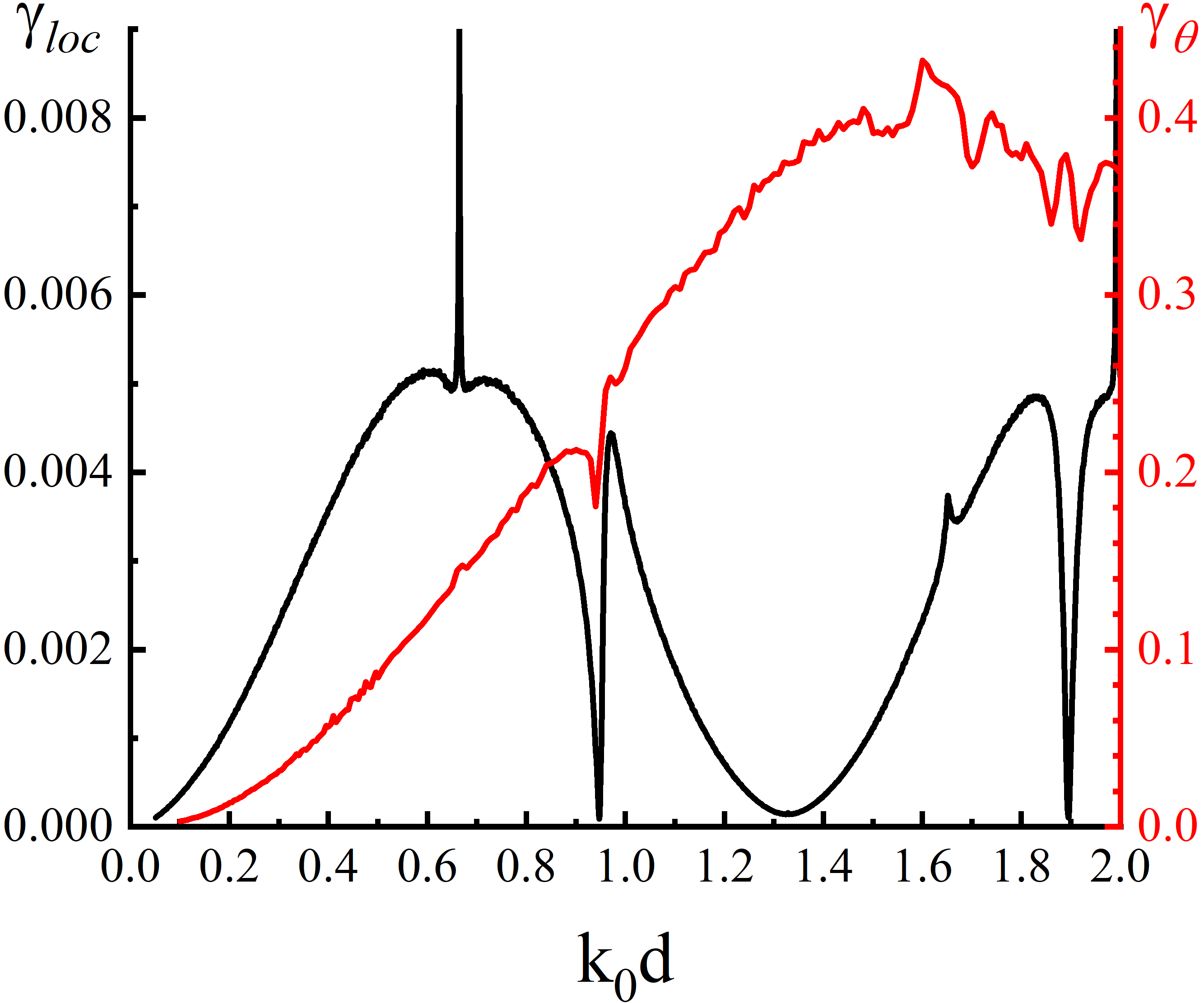}
	\caption{\label{fig:lyap-pol}%
		Frequency dependencies of \(\gamma_{loc}\) (black line, left scale) and \(\gamma_\theta\) (red line, right scale). Parameters of layers are identical to those in Fig.~\ref{fig:pdf-theta}.}
\end{figure}

The approximately linear growth of the unwrapped angle variance is consistent with a diffusive contribution to polarization evolution. A related stochastic description in terms of the Stokes parameters was developed in~\cite{ref25}. The nonuniform stationary distribution observed here indicates that diffusion with a constant coefficient in the orientation angle alone is insufficient to describe the polarization statistics. A detailed description of the effect is beyond the scope of the present work, which focuses on the directly determined randomization lengths.

\section{Lengths of Anderson localization and polarization randomization}
\label{sec:lengths}

The existence of a single characteristic length scale in a physical process provides a strong argument for applying scaling theory~\cite{ref31,ref38}. This approach has been applied to describe one-dimensional localization in disordered systems. However, the interplay of multiple distinct length scales complicates the study~\cite{ref32,ref33,ref34,ref35,ref36}. Consequently, the relationship between the Anderson localization length \(\xi=\gamma_{loc}^{-1}\) and the polarization randomization lengths (\(L_\theta=\gamma_\theta^{-1}\) or \(L_\chi=\gamma_\chi^{-1}\)) is of fundamental importance.

\begin{figure}[t]
	\includegraphics[width=\columnwidth]{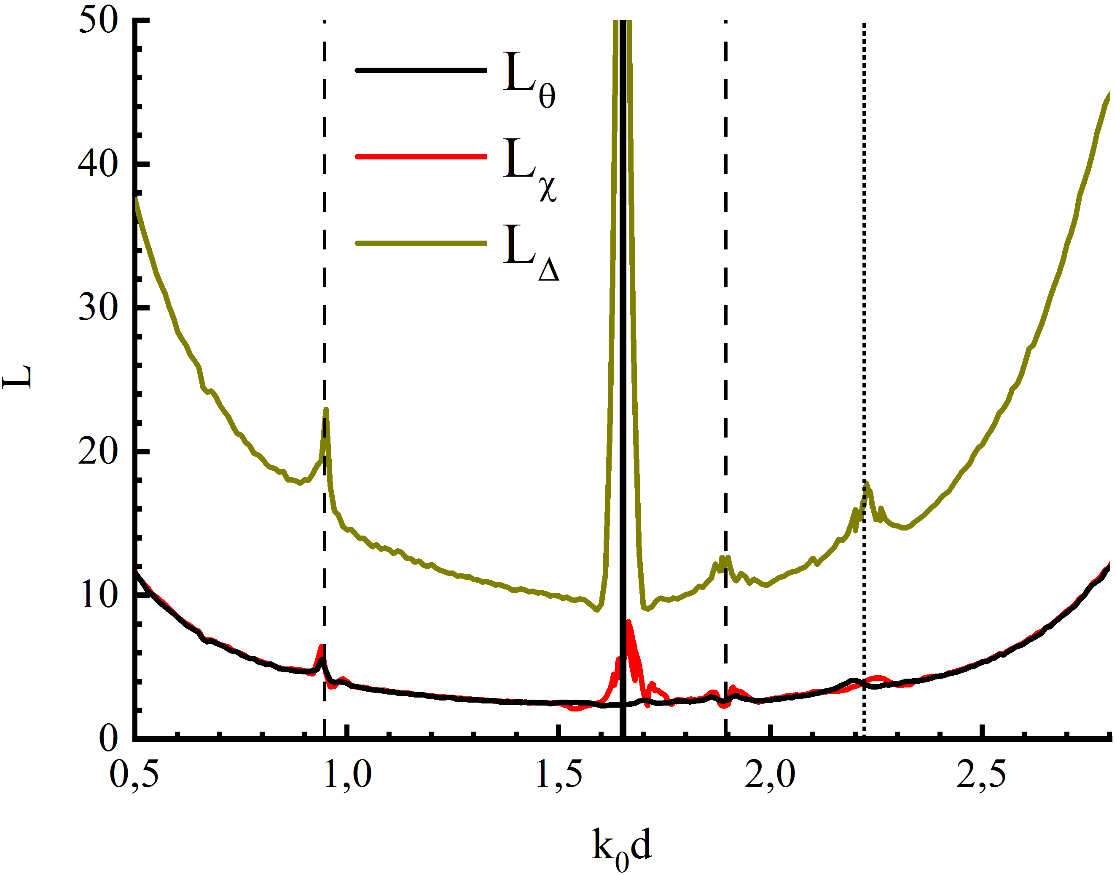}
	\caption{\label{fig:lengths}%
		Frequency dependencies of randomization lengths \(L_\theta\), \(L_\chi\), and \(L_\Delta\). Parameters of layers are identical to those in Fig.~\ref{fig:pdf-theta}.}
\end{figure}

For wave propagation normal to the layers, the considered system is characterized by only one Lyapunov exponent. This is because the randomization of polarization leads to a complete ``forgetting'' of the initial polarization state.

The Lyapunov exponent is defined as
\begin{equation}
	\gamma_{loc}
	=
	-\frac{\langle \ln |t|\rangle}{L},
	\label{eq:lyap}
\end{equation}
where \(L\) is the total thickness of the random system, which must exceed the localization length \(\xi\) and the polarization randomization length \(L_{pol}\). The quantity \(t=\sqrt{|t_x|^2+|t_y|^2}\) is the modulus of the total amplitude transmission coefficient. The angle brackets \(\langle\cdots\rangle\) denote averaging over an ensemble of random system realizations.

Numerical simulations (see Fig.~\ref{fig:lyap-pol}) reveal that the inverse polarization randomization length \(\gamma_{pol}\) differs significantly from the Lyapunov exponent \(\gamma_{loc}\) in both magnitude and qualitative frequency dependence. While \(\gamma_{pol}\) grows steadily over a wide frequency range, the frequency dependence of \(\gamma_{loc}\) exhibits several extrema.

\begin{figure*}[t]
	\subfloat[\label{fig:phase-pdf-a}]{\includegraphics[width=0.48\textwidth]{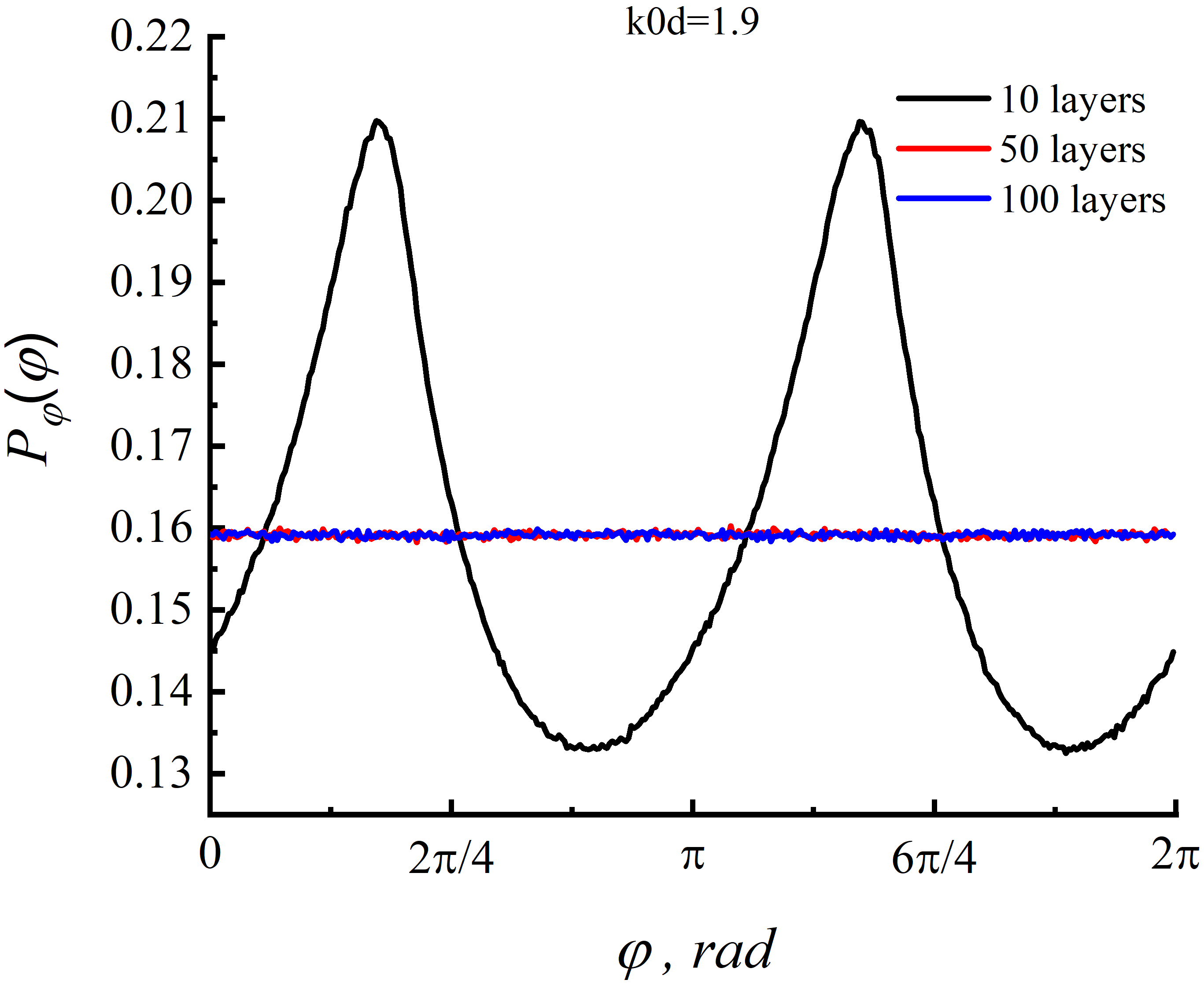}}
	\hfill
	\subfloat[\label{fig:phase-pdf-b}]{\includegraphics[width=0.48\textwidth]{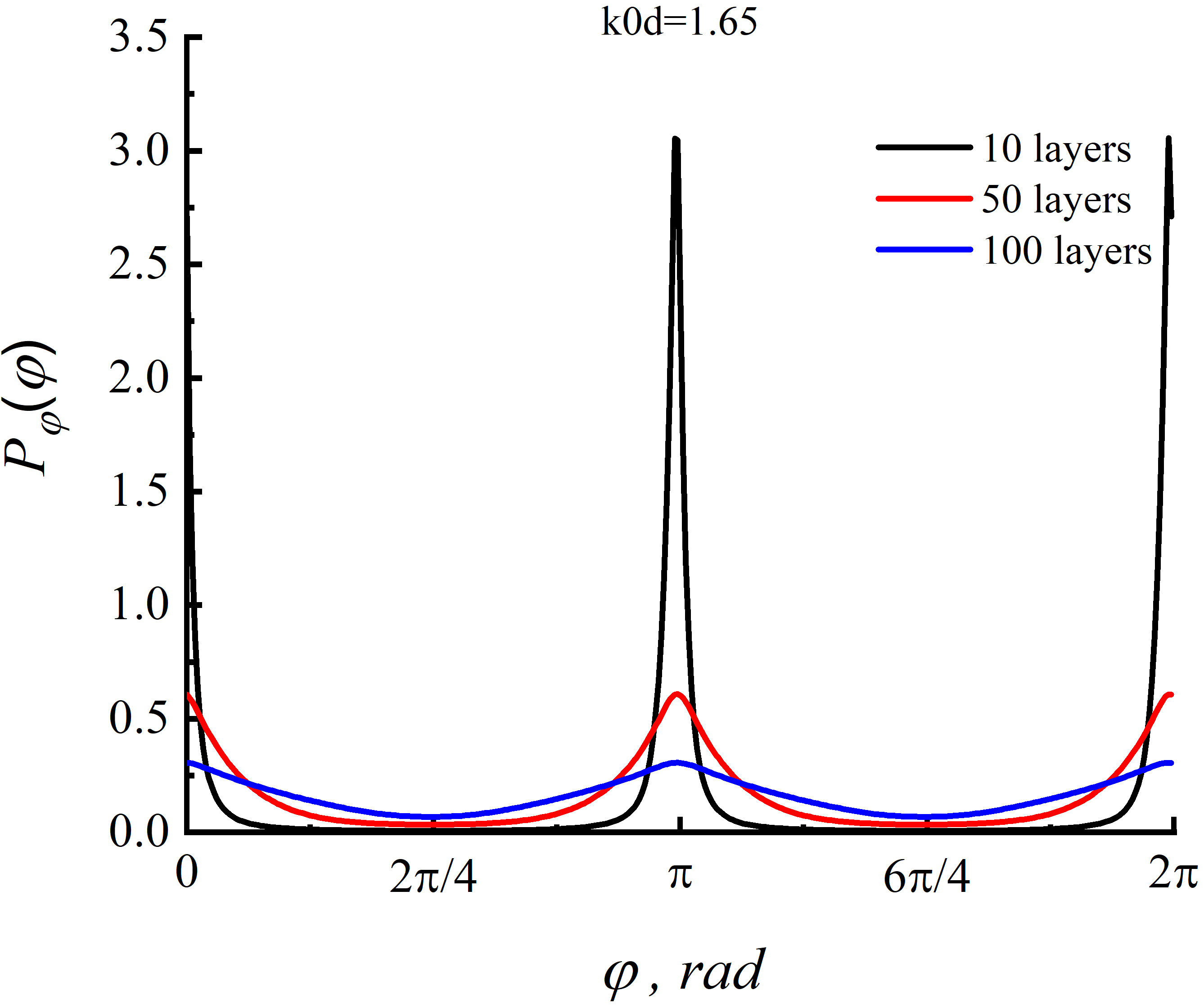}}
	\caption{\label{fig:phase-pdf}%
		Density functions of the reduced transmission coefficient phase for systems of 10, 50, and 100 layers at frequency (a) \(k_0d=1.9\) and (b) \(k_0d=1.65\). Parameters of layers are identical to those in Fig.~\ref{fig:pdf-theta}; ensemble size is \(10^7\).}
\end{figure*}

The minima in \(\gamma_{loc}\) at specific frequencies correspond to Fabry--Perot resonances within individual layers. In particular, the minima at \(k_0d\approx0.947\) and \(k_0d\approx1.89\) correspond to resonances for the extraordinarily polarized component, occurring when \(k_0d\sqrt{\varepsilon_e}\approx\pi,2\pi\), etc. Around \(k_0d\approx0.947\) the function \(\gamma_{loc}(k_0)\) (and consequently \(t(k_0)\)) exhibits an asymmetric profile. This asymmetry results from Fano resonances~\cite{ref39} at each layer due to the coupling between two distinct oscillatory modes. Fano resonances are a general phenomenon in systems with coupled modes.

The minimum at \(k_0d\approx1.33\) corresponds to a Fabry--Perot resonance of a special type, involving an ordinary wave propagating in one direction and an extraordinary wave propagating in the opposite direction, which interact via scattering at the layer boundary. This resonance condition is \(k_0d(\sqrt{\varepsilon_e}+\sqrt{\varepsilon_o})\approx2\pi\), yielding \(k_0d\approx1.328\).

Finally, let us analyze the character of the peak at \(k_0d\approx0.664\). This feature arises from Bragg reflection occurring at each pair of layers with misaligned optical axes~\cite{ref14,ref23,ref40}. The Bragg condition for this reflection type is \(k_0(\sqrt{\varepsilon_e}+\sqrt{\varepsilon_o})d\approx\pi\). Because the system is degenerate (all layers are identical), this Bragg reflection is absent at the twofold frequency \(k_0d\approx1.328\)~\cite{ref14}. Consequently, a minimum in the Lyapunov exponent forms at \(k_0d\approx1.328\), related to the aforementioned Fabry--Perot resonance.

Thus, the polarization randomization length and the localization length are two distinct characteristic scales of a random system of anisotropic layers.

\section{Lengths of phase and polarization randomization}
\label{sec:phase}

Along with the self-averaging of the Lyapunov exponent, phase randomization occurs as a wave propagates through a disordered system. The phase randomization serves as a foundational step for developing scaling theories based on a random \(T\)-matrix approach~\cite{ref31,ref38}. The distribution of the reduced transmission coefficient phase, \(\varphi\) (mapped to the interval \([0,2\pi]\)), converges to a stationary nonuniform distribution \(P_{\varphi}(\varphi|\infty)\) as the system length increases~\cite{ref41}.

Previously, we introduced the phase randomization length \(L_{ph}\), defined via the residual \(S\) between the phase probability density for a finite system thickness \(L\), \(P_{\varphi}(\varphi|L)\), and the stationary phase probability density \(P_{\varphi}(\varphi|\infty)\) attained in long systems~\cite{ref41}:
\begin{equation}
	\mu(L)
	=
	\int_0^{2\pi}
	\left|P_{\varphi}(\varphi|L)-P_{\varphi}(\varphi|\infty)\right|^2
	\,d\varphi.
	\label{eq:mu}
\end{equation}
The residual decays exponentially,
\begin{equation}
	\mu(L)\propto \exp\left(-L/L_{ph}\right),
	\label{eq:mu-decay}
\end{equation}
which defines \(L_{ph}\).

In the isotropic case considered in~\cite{ref41}, the phase \(\varphi\) is unique. In the anisotropic system studied here, radiation can propagate through several channels, which gives rise to several distinct phases. Let \(t_{ij}\) and \(\varphi_{ij}\) denote the complex transmission coefficient and its phase along the \(j\)-axis (\(x\) or \(y\)) for an incident wave polarized along the \(i\)-axis (\(x\) or \(y\)). We consider the co-polarized phases \(\varphi_{xx}\) and \(\varphi_{yy}\), i.e., the phases of the transmission coefficients for incident and transmitted polarizations along the same axis. These phases have stable statistics, unlike the cross-polarized phases \(\varphi_{xy}\) and \(\varphi_{yx}\): the co-polarized amplitudes vary smoothly due to energy transfer between polarization channels, and their phases randomize gradually via random jumps at layer boundaries. Here, we investigate the randomization length \(L_\Delta\) for the difference between phase distributions for \(\varphi_{xx}\) and \(\varphi_{yy}\):
\begin{equation}
	\begin{split}
		\mu_{x-y}(L)
		&=
		\int_0^{2\pi}
		\left|P_{\varphi_{xx}}(\varphi|L)-P_{\varphi_{yy}}(\varphi|L)\right|^2
		\,d\varphi\\
		&\sim
		\exp\left(-L/L_\Delta\right).
	\end{split}
	\label{eq:mu-xy}
\end{equation}

Note that the rotation angle \(\theta\) and ellipticity angle \(\chi\) of the polarization ellipse depend on the reduced phase \(\Delta_i=\mathrm{Arg}(t_{ix})-\mathrm{Arg}(t_{iy})\) and also on the amplitudes of the transmission coefficients, \(|t_{ix}|\) and \(|t_{iy}|\). Therefore, the phase randomization length and polarization randomization lengths are expected to be related.

Fig.~\ref{fig:lengths} shows the calculated randomization lengths \(L_\theta\), \(L_\chi\), and \(L_\Delta\). For most frequencies, the randomization length for the principal axes orientation and ellipticity is approximately four times shorter than \(L_\Delta\). Sharp peaks in the phase randomization length occur when the phase thickness of a layer---phase accumulation over one layer---is a multiple of \(\pi\) for one of the polarizations, i.e., \(\rho_e=k_0d\sqrt{\varepsilon_e}=\pi n\) (\(n\in\mathbb{Z}\)) for the extraordinary wave (dashed lines in Fig.~\ref{fig:lengths} show the cases \(n=1\) and \(n=2\)), or \(\rho_o=k_0d\sqrt{\varepsilon_o}=\pi n\) (\(n\in\mathbb{Z}\)) for the ordinary wave (dotted line in Fig.~\ref{fig:lengths} shows the case \(n=1\)). In such cases (e.g., at \(k_0d\approx0.947\)), phase randomization is driven only by the phase progression along one of the layer's axes. Similar peaks occur when the difference in optical thicknesses is \(\rho_e-\rho_o=\pi\), which also leads to a sharp increase in the phase randomization length (solid line in Fig.~\ref{fig:lengths}).

Fig.~\ref{fig:phase-pdf} presents phase probability density functions for systems with different numbers of layers. At \(k_0d=1.9\), the phase randomization length is small, and the phase distribution quickly converges to its stationary form. Conversely, at \(k_0d\approx1.65\), disorder in the layers' optical thicknesses appears suppressed, leading to a significantly slower phase randomization process.

It should be noted that the ellipticity angle \(\chi\) is small, \(\chi\sim\sin(\mathrm{Arg}(t_x)-\mathrm{Arg}(t_y))\), when \(|\mathrm{Arg}(t_x)-\mathrm{Arg}(t_y)|\approx\pi n\), \(n\in\mathbb{Z}\). Therefore, at frequencies where \(\rho_e-\rho_o\approx\pi\), disorder is suppressed, and \(L_\chi\) sharply increases following \(L_\Delta\). At the same time, \(L_\theta\) does not exhibit such sharp behavior near this point because \(\theta\) is less sensitive to the difference \(\mathrm{Arg}(t_x)-\mathrm{Arg}(t_y)\). Thus, randomization occurs primarily through energy transfer between polarization channels.

\section{Summary}
\label{sec:summary}

We have studied the propagation of electromagnetic waves through a random layered system composed of uniaxial materials, where the optic axes of the layers are randomly oriented within the layer plane. For sufficiently long systems, the probability density functions of both the orientation and the ellipticity of the transmitted wave's polarization ellipse become independent of the incident wave's polarization. This indicates that polarization randomization---or ``forgetting''---occurs. We have introduced a characteristic length scales for this randomization. These length scales are intrinsic property of the random system, distinct from the localization length.

We have demonstrated that the variance of the polarization ellipse rotation angle grows linearly with system thickness. This behavior supports the interpretation that the polarization randomization process is diffusive in nature. The existence of a finite thickness scale for randomization (absent in unrestricted diffusion) arises because the diffusion of the polarization ellipse rotation angle is confined to the range \(\theta\in(-\pi/2,\pi/2]\) with periodic boundary conditions.

Finally, we have investigated the phase randomization length of the transmission coefficients in relation to polarization randomization. The polarization randomization lengths are proportional to the phase randomization length, except in certain regions where phase disorder is suppressed due to phase conditions for one or both polarizations.

Our results reveal a multiscale character of polarized-wave transport in disordered anisotropic layered media. The localization length, the polarization randomization lengths associated with the orientation and ellipticity of the polarization ellipse, and the phase randomization length exhibit distinct frequency dependences. Thus, the loss of polarization memory involves distinguishable randomization scales, and neither its frequency dependence nor that of its individual characteristics (orientation and ellipticity) can generally be inferred from the localization length alone.

\bibliography{randomization}

\end{document}